\documentclass[floatfix,aps,amsmath,nofootinbib,onecolumn,10pt]{revtex4}

\usepackage{amsmath}
\usepackage{url}
\usepackage{multirow}
\usepackage{graphicx}
\usepackage{bm}
\usepackage{rotating}
\usepackage{array}

\begin{document}

\title{Constraints on Scale-Dependent $A_{\rm{L}}(\ell)$ from Planck and ACT DR6: Phenomenological Exploration and Insights from Combined CMB and Lensing Probes}

\author{Lu Chen\footnote{Corresponding Author: chenlu@sdnu.edu.cn}, Pei-Yuan Xu, Yu-Jun Dong, Yang Han, Guo-Hao Li}
\affiliation{ Shandong Provincial Key Laboratory of Light Field Manipulation Physics and Applications \\ $\&$ School of Physics and Optoelectronics, \\Shandong Normal University, Jinan 250358, China\\} 
\date{\today}

\begin{abstract}

The CMB lensing amplitude $A_{\rm L}$ is a key consistency test of the standard $\Lambda$CDM model, and recent high-resolution data give weak hints of a scale-dependent lensing amplitude. We explore this possibility with a set of phenomenological parametrizations. Using the joint Planck and ACT DR6 data, we define a primary-only dataset P-ACT (TT, TE and EE) and an extended dataset P-ACT+Lensing that adds the joint lensing-potential reconstruction $C_\ell^{\phi\phi}$. Three forms are considered: the constant $A_{\rm L}$, a logarithmic form $A_{\rm L}(\ell)=A_0+B_0\log(\ell/\ell_0)$, and a power-law form $A_{\rm L}(\ell)=A_0+B_0(\ell/\ell_0)^{\alpha_{\rm L}}$, each tested at five pivots $\ell_0=30,\ 100,\ 600,\ 800$ and $3000$. Sampling is performed with Cobaya and CAMB, and models are compared through $\Delta{\rm DIC}$. 
For the constant-$A_{\rm L}$ model we obtain $A_{\rm L}=1.077\pm0.041$ from P-ACT and $A_{\rm L}=1.049\pm0.034$ from P-ACT+Lensing, with $\Delta{\rm DIC}$ changing from $-1.170$ to $+2.486$. The logarithmic model shows no significant departure of $B_0$ from zero at any pivot, with $|\Delta{\rm DIC}|<2$ and conclusions independent of $\ell_0$.
%, which limits the running to a fractional change of $A_{\rm L}$ of at most about ten percent across $30\le\ell\le3000$.  
The fitted running restricts the allowed variation of $A_{\rm L}$ to at most about ten percent across $30\le\ell\le3000$ at 68$\%$ C.L..
The power-law model gives marginal preferences only in some primary-only fits, which vanish once the lensing reconstruction is included, and it suffers from strong parameter degeneracy. The data are therefore consistent with $A_{\rm L}(\ell)\equiv1$, only very mild scale dependence survives, and the primary-only hints are more likely due to parameter degeneracies or residual systematics than to a genuine modification of CMB lensing.

\end{abstract}

\pacs{???}

\maketitle

%%%%%%%%%%%%%%%%%%%%%%%%%%%%%%%%%%%%%%%%
%%%%%%%%%%%%%%%%%%%%%%%%%%%%%%%%%%%%%%%

\section{Introduction}
\label{sec:intro}

The $\Lambda$ cold dark matter ($\Lambda$CDM) model is considered as the standard theoretical framework for cosmic evolution and cosmic structure formation from primordial density fluctuations. Measurements of cosmic microwave background (CMB) anisotropies provide the most precise observational evidence to support this model. During the flight from the last scattering surface to observers, CMB photons pass through gravitational potentials generated by large-scale cosmic structures. These potentials bend photon trajectories, and this physical process is called CMB lensing effect \cite{Sasaki:1988za,Zaldarriaga:1998ar,Seljak:1995ve}. 
It encodes independent information on the late-time matter distribution and offers a powerful probe of the late-time matter power spectrum, the growth of cosmic structure, and gravitational theories on large scales.
%It carries unique information about late-time matter distribution. It can constrain the late-time matter power spectrum and the growth speed of cosmic structures. It also offers a reliable way to test gravity theories on large cosmic scales. 
Meanwhile, lensing signals help researchers identify foreground residuals and systematic biases in primary CMB data analysis.

The lensing amplitude parameter $A_{\rm L}$ acts as a key tool to test the consistency of the standard $\Lambda$CDM model \cite{Planck:2018vyg,Lewis:2006fu,Calabrese:2008rt}. Two different definitions of $A_{\rm L}$ widely appear in published works. The first definition treats $A_{\rm L}$ as a global smoothing factor. This factor rescales lensing distortion signals on primary CMB temperature and polarization power spectra without altering the underlying lensing potential power spectrum $C_{\ell}^{\phi\phi}$. The second definition treats $A_{\rm L}$ as the normalization constant of reconstructed lensing potential power spectrum $C_{\ell}^{\phi\phi}$. This work only focuses on the second definition. 
%We define the scale-dependent lensing amplitude as
%\begin{equation}
%A_{\rm L}(\ell) \equiv \frac{\hat{C}_{\ell}^{\phi \phi}}{C_{\ell}^{\phi \phi, \rm fid}},
%\end{equation}
%where $\hat{C}_{\ell}^{\phi\phi}$ means the lensing power spectrum reconstructed from CMB sky maps. $C_{\ell}^{\phi\phi,\rm fid}$ stands for the lensing power spectrum predicted by the fiducial $\Lambda$CDM cosmology.

Previous works have derived tight limits on constant $A_{\rm L}$ using data from Planck satellite and ground-based high-resolution CMB telescopes \cite{Planck:2018vyg,Efstathiou:2019mdh,Han:2026mfe,Ben-Dayan:2024uvx,Peng:2025nez,ACT:2025qjh,AtacamaCosmologyTelescope:2025blo}. 
The Planck satellite covers multipoles up to $\ell=2500$, and its 2018 data \cite{Planck:2018vyg, 1907.12875} release uses primary CMB temperature and polarization spectra. Its constraint on the global smoothing $A_{\rm L}$ agrees with the prediction of fiducial $\Lambda$CDM. 
Ground-based telescopes such as the Atacama Cosmology Telescope (ACT) \cite{LaPosta:2026tzv,ACT:2023oei} and the South Pole Telescope (SPT) \cite{SPT:2004qip,SPT:2014wbo,SPT-3G:2026uol,SPT-3G:2026kbu} break the multipole limit of Planck. Specifically, the ACT DR6 dataset \cite{2503.14452,2304.05203,2304.05202} can reach multipoles as high as $\ell\simeq8500$, which enables us to probe far smaller angular scales inaccessible to Planck. With such high-resolution data, ACT reconstructs lensing potential power spectra with high signal-to-noise ratios on small angular scales. When researchers divide reconstructed $C_{\ell}^{\phi\phi}$ into different multipole bins, they find weak hints of scale-dependent deviations from the standard $A_{\rm L}=1$. 
%All these existing analyses adopt a fixed constant lensing amplitude. They cannot capture multipole-dependent variations of the lensing amplitude.
Existing studies mainly use constant $A_{\rm L}$ or discrete binning methods \cite{2409.15457,1807.06210,2503.14452}. They lack different continuous parametric models to describe the $\ell$-dependent evolution of $A_{\rm L}$ from their combined datasets.
%Multiple bin-by-bin analyses suggest the effective lensing amplitude changes with multipole $\ell$. This result motivates us to build a scale-dependent function $A_{\rm L}(\ell)$. Most existing studies about $A_{\rm L}(\ell)$ only use discrete binning methods. 
%No published work systematically compares different continuous parametric forms. 

Besides, the physical origin of such scale dependence remains unclear. Several possible physical explanations exist. 
For example, first, residual foreground pollution (including Galactic dust and extragalactic point sources) biases CMB maps used for lensing reconstruction \cite{Sanz:1998rpf,Schaan:2018tup,Sailer:2020lal,SPT-3G:2026hcd}. 
Second, features in the primordial power spectrum pass through transfer functions and change late-time matter clustering signals \cite{Broadhurst:1994qu,CosmoVerseNetwork:2025alb,RoyChoudhury:2025iis,Hou:2025wqh}. 
Third, modified general relativity changes the growth rate of density perturbations or the Poisson equation connecting matter overdensity and lensing potential \cite{Schmidt:2008hc,Peel:2018aly,Nguyen:2023fip,Brouwer:2021nsr,Moffat:2008gi}. 
One single parameterization cannot separate these competing physical effects. 
Therefore, multiple evolutionary models are necessary, conduct quantitative model selection, and distinguish possible physical causes across different angular scales.

In this work, the constant $A_{\rm L}$ model serves as the baseline benchmark throughout this analysis, alongside two continuous parametric forms describing scale-dependent $A_{\rm L}(\ell)$: the logarithmic and power-law models \cite{Hojjati:2015qwa,Reynoso:2022vrn,Ben-Dayan:2024uvx,Renzi:2017cbg,Mokeddem:2022bxa,DiValentino:2017rcr}.
Constraints on these models are derived from combined CMB measurements released by Planck and ACT DR6 via Markov Chain Monte Carlo (MCMC) within the Cobaya package \cite{Torrado:2020dgo}, with theoretical CMB power spectra computed by the Boltzmann solver---CAMB \cite{Howlett:2012mh,Lewis:1999bs}. Model performance is quantified using complementary criteria including $\Delta\chi^2$ and the Deviance Information Criterion (DIC) \cite{Liddle:2007fy,Spiegelhalter:2002yvw}.
Quantitative bounds on the scale-dependent lensing amplitude may provide tentative clues to discriminate competing physical mechanisms behind potential scale-dependent lensing deviations.

This paper is organized as follows. In Sec.~\ref{sec:the}, we describe the parametric models for scale-dependent $A_{\rm L}(\ell)$. Sec.~\ref{sec:data} details the observational datasets, the statistical inference framework, and the model comparison criteria employed in this work. In Sec.~\ref{sec:res}, we give the constraints for each model and present the quantitative model comparison results. 
Sec.~\ref{sec:dis} is devoted to physical interpretation and origin discrimination. 
We summarize our conclusions and discuss future prospects in Sec.~\ref{sec:sum}.

\section{Phenomenological Models for Scale-Dependent $A_{\rm L}(\ell)$}
\label{sec:the}

As CMB photons propagate from the last-scattering surface toward observers, gravitational potentials along the line of sight bend their paths, an effect referred to as CMB lensing. These light deflections rearrange the apparent temperature and polarization fluctuations on the sky and produce measurable signatures within the CMB angular power spectra \cite{Planck:2018vyg}.
The lensing potential power spectrum, which governs the smearing of primary CMB anisotropies, is rescaled via the phenomenological parameter $A_{\rm{L}}$ according to the transformation
\begin{equation}
C_{\ell}^{\phi \phi} \to A_{\rm{L}} C_{\ell}^{\phi \phi}.
\end{equation}
This modified lensing potential spectrum feeds into all subsequent lensing calculations, so the scaling affects both lensed primary CMB spectra and theoretical templates for the reconstructed lensing power spectrum.
In the standard $\Lambda$CDM model, the CMB lensing amplitude assumes the constant value $A_{\rm L}=1$. 
Multiple previous works have noted moderate observational tension associated with this fixed lensing normalization. To investigate possible scale-dependent departures from the baseline prediction, we adopt two distinct phenomenological parameterizations for $A_{\rm L}(\ell)$, alongside the widely used constant-$A_{\rm L}$ extension of $\Lambda$CDM as a reference benchmark.

\begin{figure}[]
\begin{center}
\includegraphics[scale=0.55]{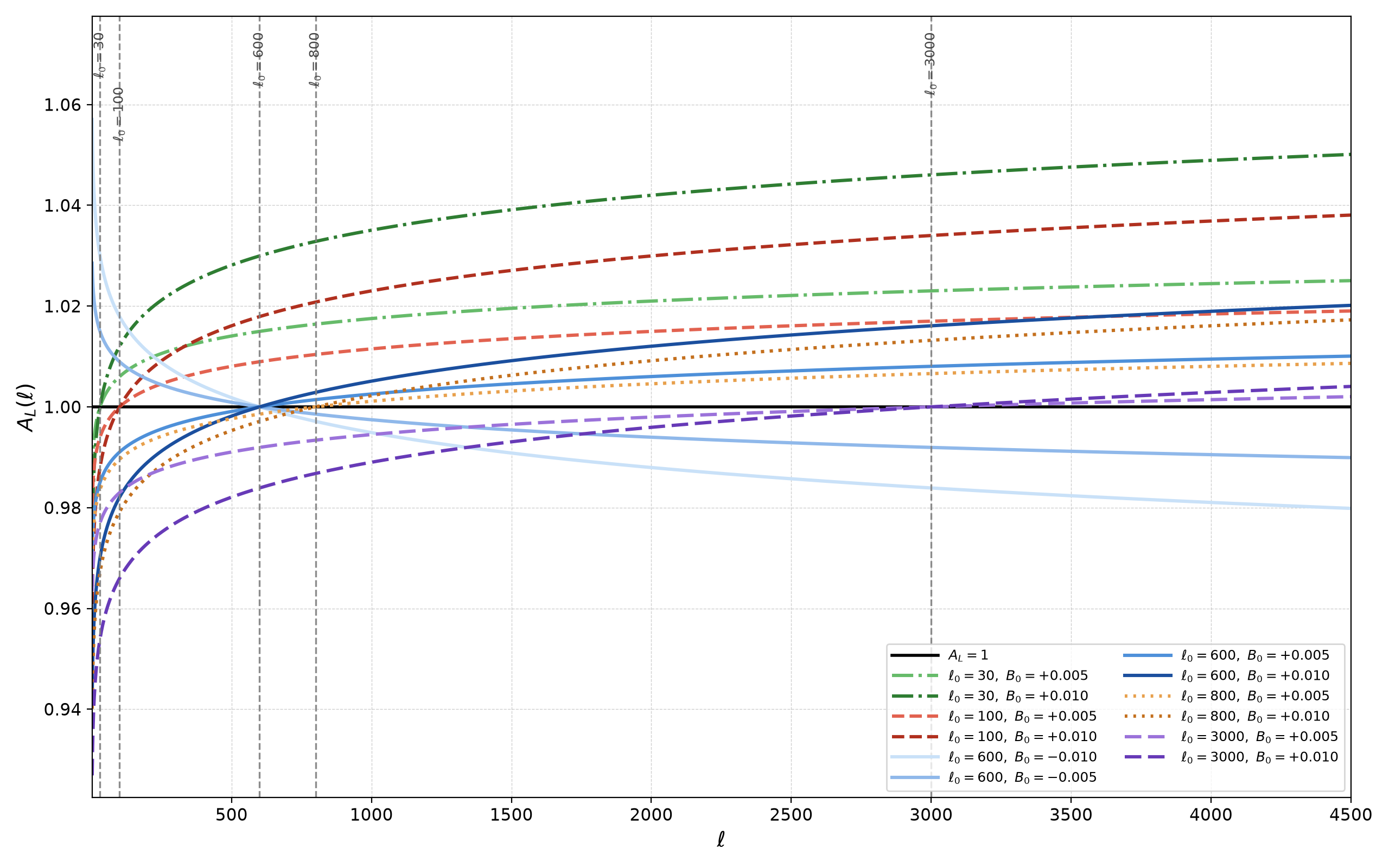}
\end{center}
\caption{Scale dependence of $A_{\rm{L}}(\ell)$ for the Log model in the case of $A_0=1$, with $\ell\in[2,4500]$. The black solid line marks the standard value $A_L=1$ in the $\Lambda$CDM model. 
%From light to dark, $\ell_0=30,100,600,800,3000$ with $B_0=0.0488,0.0957,0.0478,0.0404,-0.0244$, respectively. Red solid lines: pow model $A_L=A_0+B_0(\ell/\ell_0)^{\alpha_L}$ with $A_0=1$; from light to dark, $\ell_0=30,100,600,800,3000$ with $(B_0,\alpha_L)=(0.1820,-0.48),(-0.0625,-0.499),(0.0886,0.182),(-0.1209,2.089),(-0.4365,3.892)$, respectively. 
Gray dashed vertical lines mark the positions of $\ell_0$.}
\label{fig:allog}
\end{figure}

Our first scale-dependent ansate adopts a logarithmic form to describe smooth evolution of the lensing amplitude with multipole (denoted as the Log model hereafter) \cite{Reynoso:2022vrn,Renzi:2017cbg,Mokeddem:2022bxa,DiValentino:2017rcr},
\begin{equation}
A_{\rm L}(\ell) = A_{0} + B_{0}\log\left(\frac{\ell}{\ell_0}\right).
\label{eq:log}
\end{equation}
At the pivot multipole $\ell=\ell_0$, the lensing amplitude simplifies to $A_{\rm L}(\ell_0)=A_{0}$. The coefficient $B_{0}$ sets the global slope of the scale dependence: $B_{0}>0$ corresponds to rising $A_{\rm L}(\ell)$ toward smaller angular scales (higher $\ell$), whereas $B_{0}<0$ indicates stronger lensing on large scales. Fig.~\ref{fig:allog} shows the evolution of $A_{\rm{L}}(\ell)$ in the range of $2 \leq \ell \leq 4500$ with a constant value $A_0=1$, combing with different values of $B_{0}$ and $\ell_0$. Here we ignore the effect of $A_0$ on the evolution, since variations only produce a vertical shift of curves, which is intuitively obvious.
Notice that for the negative values of $B_{0}$, we only show lines for $\ell_0=600$. This is because the plot is fully symmetric about the line $A_{\rm{L}}=1$ when $B_{0}$ takes its negative counterpart. As Fig.~\ref{fig:allog} and Eq.~\ref{eq:log} show, $A(\ell{_0})=1$ remains unchanged in the case of $A_0=1$.

\begin{figure}[]
\begin{center}
\includegraphics[scale=0.55]{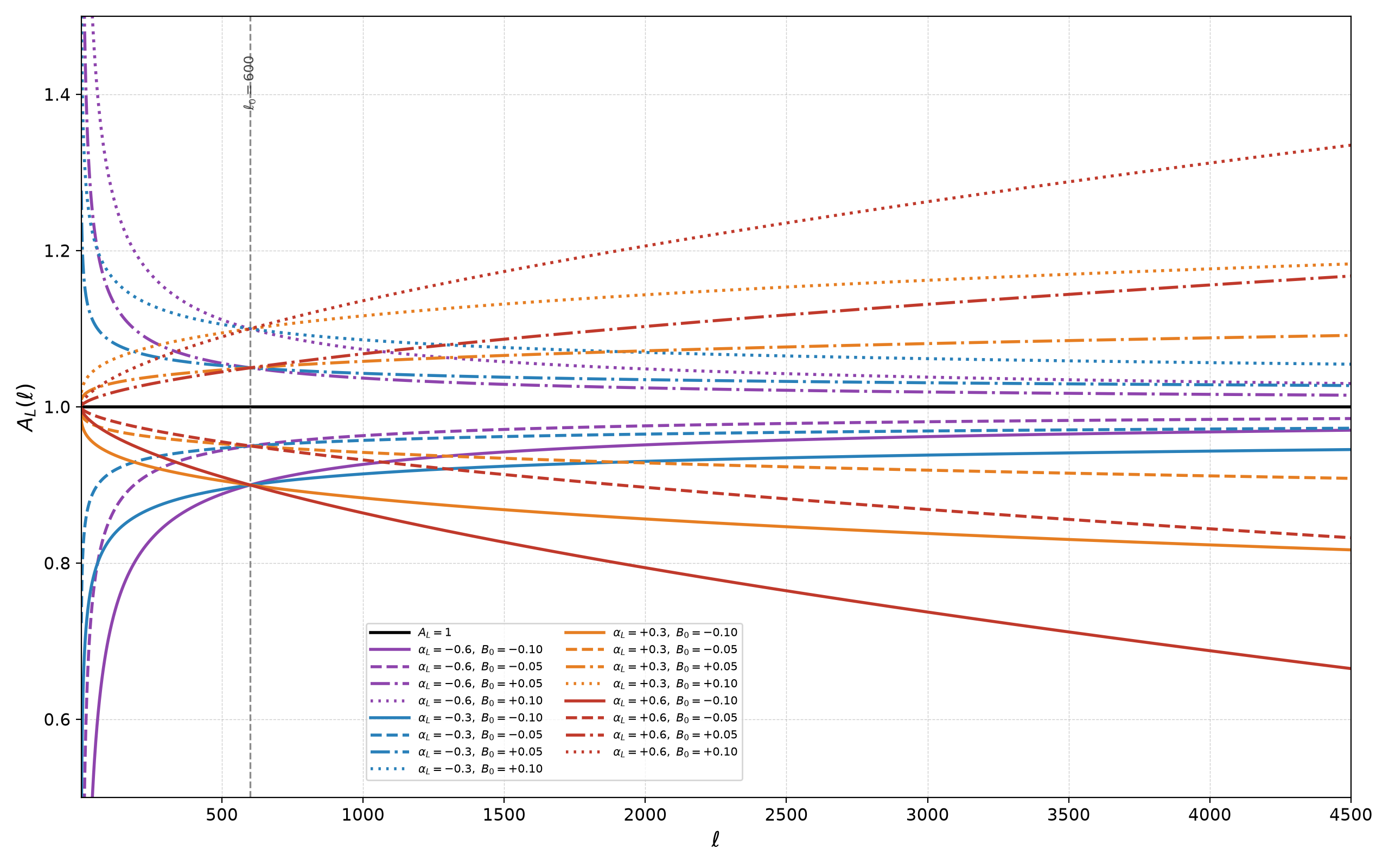}
\end{center}
\caption{Scale dependence of $A_{\rm{L}}(\ell)$ for the Power-Law model with fixed $\ell_0=600$ and $A_0=1$, for $\ell\in[2,4500]$. 
Color identifies different values of $\alpha_{\rm{L}}$: purple $-0.6$, blue $-0.3$, orange $+0.3$, red $+0.6$; line style identifies values of $B_0$: solid $-0.10$, dashed $-0.05$, dash-dotted $+0.05$, dotted $+0.10$. The black solid line marks $A_L=1$ and the gray dashed vertical line marks $\ell_0=600$. }
%Curves with $\alpha_L<0$ diverge toward low $\ell$ and are clipped at the plot boundary.}
\label{fig:alpow600}
\end{figure}

\begin{figure}[]
\begin{center}
\includegraphics[scale=0.6]{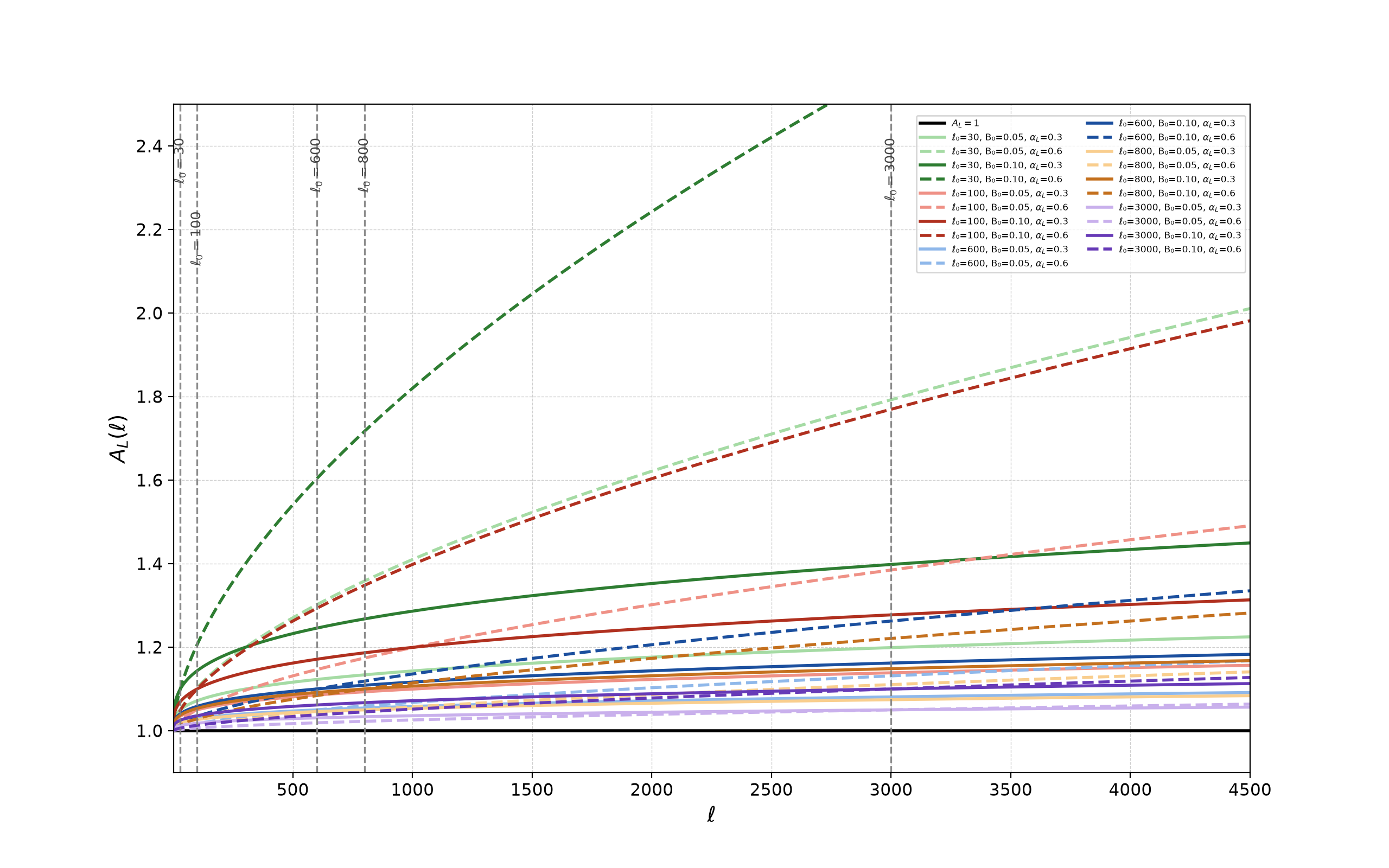}
\end{center}
\caption{Scale dependence of $A_L(\ell)$ for the Power-Law model, with $\ell\in[2,4500]$. Color identifies different values of $\ell_0$: green 30, red 100, blue 600, orange 800, purple 3000; within each group the light shade is $B_0=0.05$ and the dark shade is $B_0=0.10$; line style identifies values of $\alpha_{\rm{L}}$: solid 0.3, dashed 0.6. The black solid line marks $A_L=1$ and gray dashed vertical lines mark $\ell_0$. }
%The curve with $\ell_0=30$, $\alpha_L=0.6$, $B_0=0.10$ exceeds $A_L=2.5$ at $\ell\gtrsim2736$ and is clipped.}
\label{fig:alpow}
\end{figure}

As a second independent parameterization, we employ a power-law ansate that permits more flexible scale-dependent behavior (denoted as the Power-Law model) \cite{Hojjati:2015qwa,Renzi:2017cbg,Mokeddem:2022bxa,DiValentino:2017rcr},
\begin{equation}
A_{\rm L}(\ell) = A_{0} + B_{0}\left(\frac{\ell}{\ell_0}\right)^{\alpha_{\rm{L}}}.
\label{eq:pow}
\end{equation}
Here $A_0$ denotes the lensing amplitude evaluated at the pivot scale, $B_0$ controls the amplitude of scale-dependent corrections, and $\alpha_{\rm L}$ is the power-law index governing the trend of scale variation.
The combined sign of $B_0$ and $\alpha_{\rm L}$ determines the overall evolution. For example, for positive $\alpha_{\rm L}$, a positive $B_0$ yields stronger lensing on small scales (higher $\ell$), while negative $B_0$ suppresses small-scale lensing.
We show the scale dependence of $A_{\rm{L}}(\ell)$ with fixed $A_0=1$ and $\ell_0=600$ in Fig.~\ref{fig:alpow600}. And Fig.~\ref{fig:alpow} indicates the scale dependence of $A_{\rm{L}}(\ell)$ with fixed $A_0=1$ and varying $\ell_0$, $B_0$ and $\alpha_{\rm{L}}$. 

We emphasis that the forms considered here are purely phenomenological and are not uniquely motivated by any single fundamental theory. These parameterizations allow us to empirically search for scale-dependent deviations from $A_{\rm L}(\ell)=1$ without imposing strong prior assumptions regarding the physical origin of any potential modification to CMB gravitational lensing.
And compared with the Power-Law model, the logarithmic parametrization evolves much more mildly at large $\ell$, making it suitable for capturing subtle scale-dependent deviations. 

To probe scale-dependent deviations across distinct angular regimes, we perform separate parameter inferences with a set of representative pivot multipoles $\ell_0=30,100,600,800,3000$. The selection of each pivot is motivated by unique physical characteristics and observational features, as summarized below,

\begin{itemize}
    \item $\boldsymbol{\ell_0=30}$: Targets ultra-large scales. Previous studies discuss potential lensing-related anomalies at $\ell<30$ \cite{Ben-Dayan:2024uvx,Planck:2018lbu,Starck:2012gd}, where lensing signals exhibit notable degeneracies with the reionization optical depth $\tau$. %This pivot enables us to search for departures from $A_{\rm L}=1$ on the largest observable angular scales.
    \item $\boldsymbol{\ell_0=100}$: Located near the peak of the EE polarization spectrum ~\cite{Planck:2018vyg}. This scale separates the low-$\ell$ regime dominated by reionization signatures and intermediate multipoles governed by primary CMB fluctuations and lensing modulation.
    \item $\boldsymbol{\ell_0=600}$: Corresponds to the lower cutoff of ACT DR6 primary CMB spectra \cite{AtacamaCosmologyTelescope:2025blo}. %It defines the critical boundary: $\ell<600$ relies solely on Planck measurements, while $\ell\ge600$ can exploit joint Planck and ACT information.
    \item $\boldsymbol{\ell_0=800}$: This multipole marks a characteristic scale discussed in previous lensing analyses ~\cite{Planck:2018vyg}. Reported statistical tensions associated with constant $A_{\rm L}$ predominantly appear for $\ell<800$. Constraints below this scale rely heavily on Planck full-sky primary CMB and the Planck  component within the joint lensing measurements, while higher multipoles are dominated by small-scale information from ACT DR6. %This pivot allows us to test whether scale-dependent trends differ between Planck-dominated and ACT-dominated angular regimes.
    \item $\boldsymbol{\ell_0=3000}$: Lies in small-scale high multipoles accessible only by ACT DR6. Nonlinear matter clustering becomes prominent in this regime, and the Halofit corrections are required \cite{Jain:1996st}. %This pivot probes lensing modifications within the nonlinear regime.
\end{itemize}
Comparing constraints obtained under different pivot choices allows us to test whether any recovered scale-dependent trend is robust against the selection of $\ell_0$.

%fig: 1.cl: AL,log A, log B, pow A, pow B, pow n, 6*3 or 4, TT,TE,EE,B?2.AL(l), with MCMC mean and error

\begin{figure}[]
\begin{center}
\includegraphics[scale=0.7]{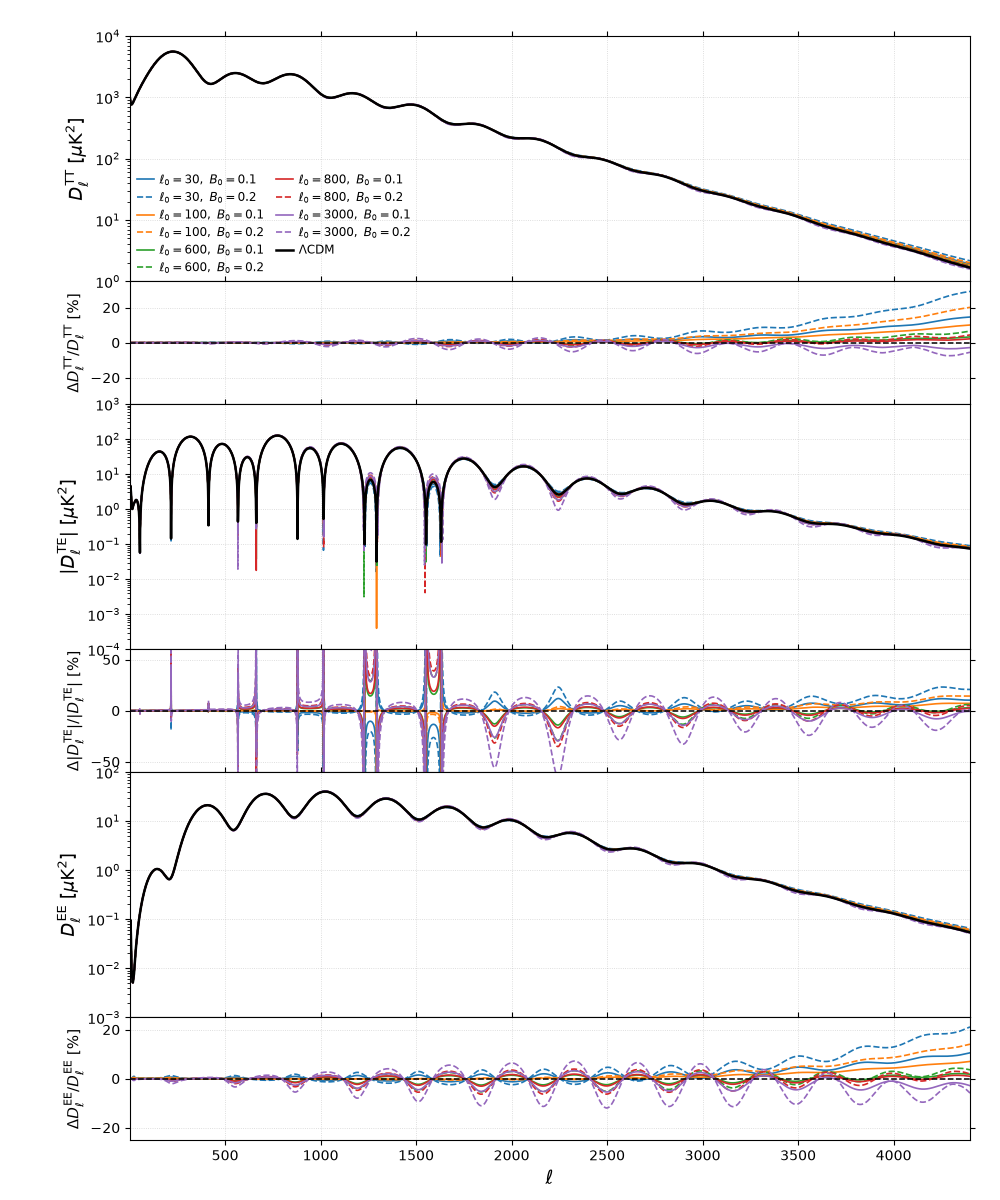}
\end{center}
\caption{Lensed CMB power spectra $D_\ell^{\rm{XY}}$ (XY$=$ TT, $|$TE$|$ and EE) and their percentage differences relative to the fiducial $\Lambda$CDM spectrum
  $\Delta D_\ell^{\rm{XY}}/D_\ell^{\rm{XY}} = (D_\ell^{\rm{XY}} - D_\ell^{\Lambda\mathrm{CDM}})/D_\ell^{\Lambda\mathrm{CDM}}\times 100\%$, for the Log model characterized by the parameters $\ell_0$ and $B_0$. We have set $A_0=1$. 
  %Curves correspond to ten parameter combinations with $\ell_0 = 30,\ 100,\ 600,\ 800$ and $3000$, and $B_0 = 0.1$ and $0.2$. 
  Colors encode different values of $\ell_0= 30,\ 100,\ 600,\ 800$ and $3000$, line styles encode varied values of $B_0$ (solid: $0.1$; dashed: $0.2$); the fiducial $\Lambda$CDM model is shown as a thick black solid line. }
  %The horizontal axis is the multipole $\ell$ in linear scale from 0 to 4000, with ticks every 500. 
  %The $\Delta D/D$ panels share symmetric $y$-axes about zero, with ranges of $\pm 35\%$, $\pm 60\%$ and $\pm 25\%$ for $TT$, $|TE|$ and $EE$, respectively; extreme values near the $|TE|$ zero-crossings are truncated.}
\label{fig:cllog}
\end{figure}

\begin{figure}[]
\begin{center}
\includegraphics[scale=0.7]{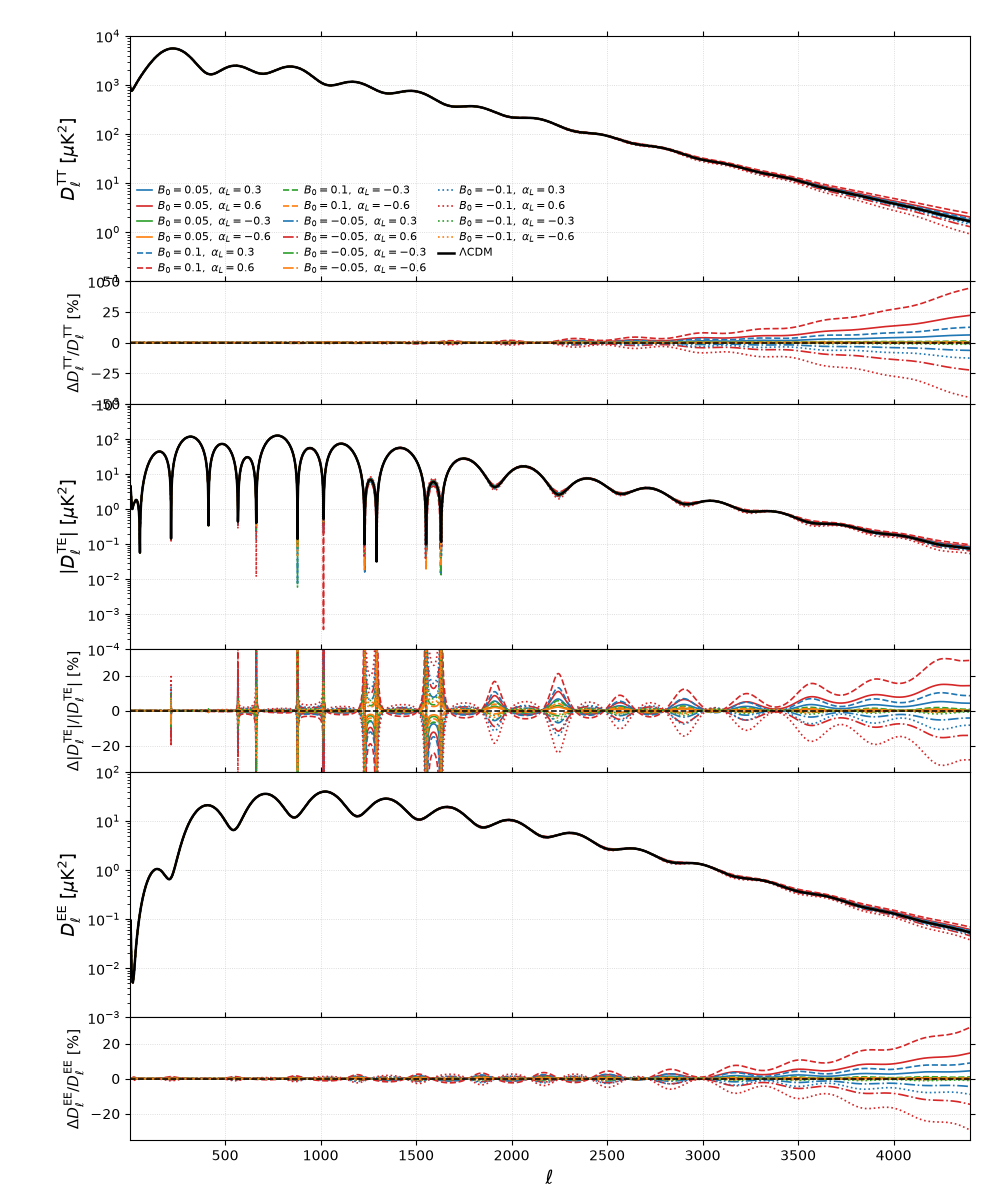}
\end{center}
\caption{Lensed CMB power spectra $D_\ell^{\rm{XY}}$ (XY$=$ TT, $|$TE$|$ and EE) and their percentage differences relative to the fiducial $\Lambda$CDM spectrum
  $\Delta D_\ell^{\rm{XY}}/D_\ell^{\rm{XY}} = (D_\ell^{\rm{XY}} - D_\ell^{\Lambda\mathrm{CDM}})/D_\ell^{\Lambda\mathrm{CDM}}\times 100\%$, for the Power-Law model with constant $\ell_0=30$ and $A_0=1$.
  characterized by the parameters $\ell_0$ and $B_0$. 
  Varying colors indicate different values of $\alpha_{\rm{L}}$ (blue: $+0.3$, red: $+0.6$, green: $-0.3$, orange: $-0.6$) and line styles encode $B_0$ (solid: $+0.05$, dashed: $+0.1$, dash-dotted: $-0.05$, dotted: $-0.1$); the fiducial $\Lambda$CDM model is shown as a thick black solid line. }
  %The horizontal axis is the multipole $\ell$ in linear scale from 0 to 4000. The $\Delta D/D$ panels share a symmetric $y$-axis about zero; extreme values near the $|TE|$ zero-crossings are truncated.}
\label{fig:clpow30}
\end{figure}

\begin{figure}[]
\begin{center}
\includegraphics[scale=0.7]{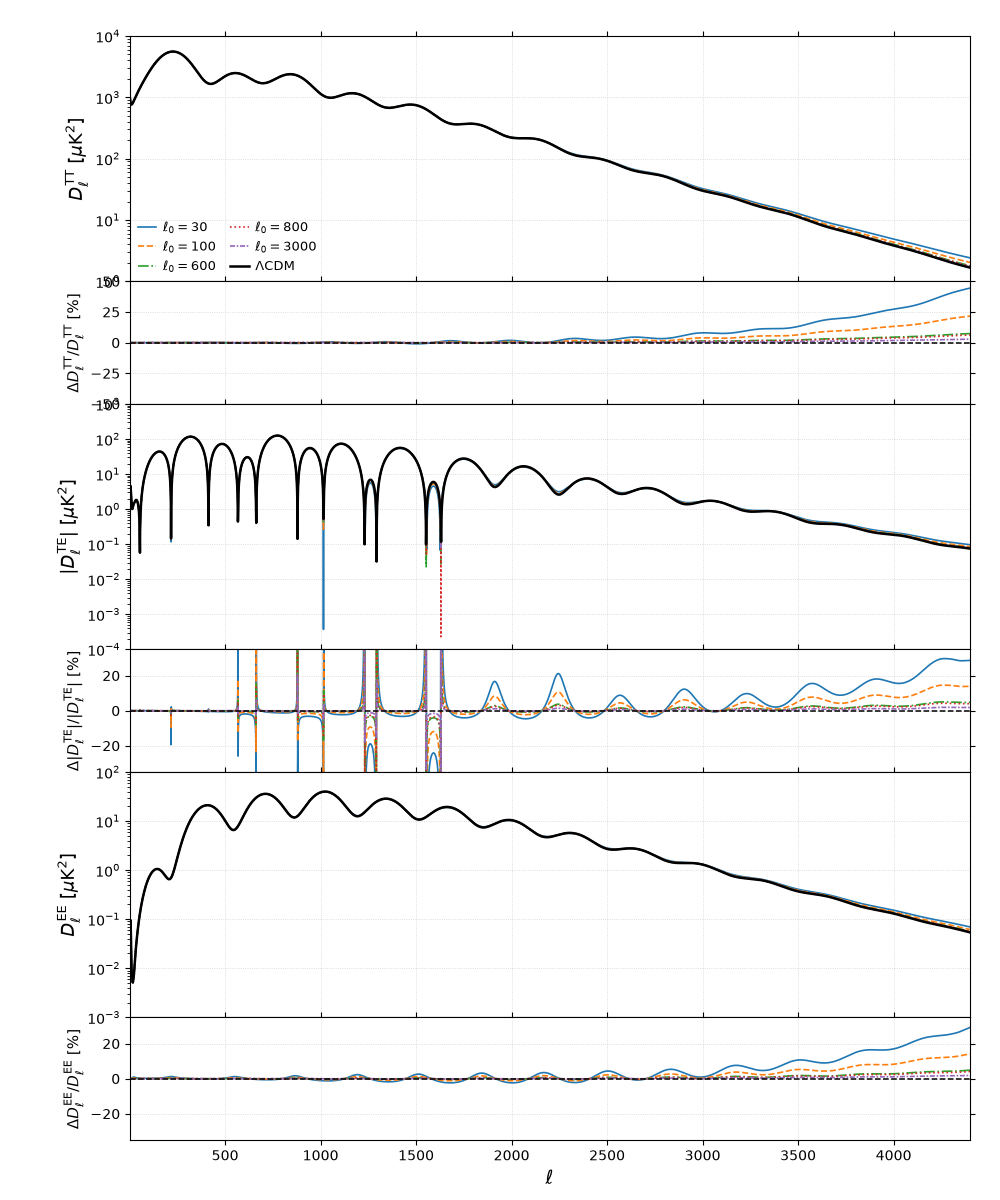}
\end{center}
\caption{Lensed CMB power spectra $D_\ell^{\rm{XY}}$ (XY$=$ TT, $|$TE$|$ and EE) and their percentage differences relative to the fiducial $\Lambda$CDM spectrum $\Delta D_\ell^{\rm{XY}}/D_\ell^{\rm{XY}} = (D_\ell^{\rm{XY}} -D_\ell^{\Lambda\mathrm{CDM}})/D_\ell^{\Lambda\mathrm{CDM}}\times 100\%$, for the Power-Law model with varying $\ell_0$. Other parameters are set as constants, $A_0=1$, $B_0=0.1$, $\alpha_{\rm{L}}=0.6$.
Curves correspond to $\ell_0 = 30,\ 100,\ 600,\ 800$ and $3000$, shown as solid blue, dashed orange, dash-dotted green, dotted red, and long-dash-dotted purple lines, respectively; the fiducial $\Lambda$CDM model is shown as a thick black solid line.}
\label{fig:clpowl0}
\end{figure}

To visualize the theoretical signatures introduced by each free parameter, we show how varying each parameter modifies the CMB angular power spectra $C_\ell^{\rm TT}$, $C_\ell^{\rm TE}$ and $C_\ell^{\rm EE}$ in Fig.~\ref{fig:cllog}-\ref{fig:clpowl0}.
%We examine the six free parameters across our scale-dependent models: the global lensing amplitude $A_{\rm L}$; $A_{\rm L}$ and $B_{\rm L}$ within the logarithmic ansate; and $A_{\rm L}$, $B_{\rm L}$ and $n$ within the power-law ansate.
%Second, we directly display the resulting lensing amplitude function $A_{\rm L}(\ell)$ as a function of multipole $\ell$ for representative parameter choices.
These plots assist readers in intuitively connecting each parameter to its imprint on
%both the lensing amplitude scale dependence and 
the CMB power spectra.

\section{Observational Datasets and Statistical Methodology}
\label{sec:data} 

\subsection{Observational Datasets}

We constrain scale-dependent $A_{\rm L}(\ell)$ models using the CAMB and Cobaya packages, employing CMB observations from Planck and ACT. 
The Planck satellite delivers full-sky CMB measurements with exceptional sensitivity to large angular scales, spanning multipoles $2\le\ell\le2500$ \cite{Planck:2018vyg,Efstathiou:2019mdh,Rosenberg:2022sdy}. 
By contrast, the ground-based telescope---ACT achieves far higher angular resolution and is capable of probing multipoles up to $\ell\simeq 8500$ \cite{AtacamaCosmologyTelescope:2025blo}.
However, ground-based CMB observations suffer from substantial atmospheric foreground contamination and large cosmic variance on very large angular scales, rendering measurements unreliable for $\ell<600$. 
Besides, we adopt a conservative upper multipole cutoff at $\ell_{\rm max}=6500$ for ACT DR6 primary spectra; modes above this threshold are discarded, as they are severely limited by instrumental noise, beam uncertainties and unresolved small-scale foreground residuals. 
The complementary multipole coverage of Planck and ACT enables tighter tests of possible scale-dependent modifications to the lensing amplitude $A_{\rm L}(\ell)$. 
The specific data likelihoods utilized in our analysis are listed below:
%The Planck satellite provides full-sky measurements with excellent sensitivity on large angular scales, while ACT DR6 dataset extends coverage to significantly smaller angular scales, 
 
\begin{itemize}
    \item Primary CMB spectra from Planck: We employ the Planck 2018 baseline primary CMB likelihoods for temperature and polarization \cite{Planck:2018vyg,Rosenberg:2022sdy}.
    The low-multipole ($2\le\ell\le29$) component consists of the Commander TT and SimAll EE roll2 polarization likelihoods. For high multipoles, we adopt the Plik lite high-$\ell$ likelihood from Planck 2018, with custom multipole cuts applied: TT power spectra are truncated at $\ell_{\rm max}=1000$, while the TE and EE polarization spectra are restricted to $\ell_{\rm max}=600$.
    These upper multipole thresholds are selected to control overlap with the ACT DR6 primary CMB dataset. While TT measurements span $600\le\ell\le1000$ in both experiments, the adopted cuts limit the overlapping polarization modes, minimizing redundant information and suppressing inconsistencies originating from differing instrumental systematic treatments within shared multipole ranges during the joint analysis of Planck and ACT data.
    \item Primary CMB spectra from ACT DR6: Following the standard data selection for ground-based ACT observations, we utilize the ACT DR6 CMB-only likelihood for the TT, TE and EE spectra ranging $600\le\ell\le6500$  \cite{AtacamaCosmologyTelescope:2025blo}. The high angular resolution of ACT enables precise measurements of small-scale CMB anisotropies, extending the accessible multipole interval beyond Planck and improving sensitivity to scale-dependent corrections of $A_{\rm L}(\ell)$ at high $\ell$.
    \item Joint Planck + ACT DR6 extended lensing reconstruction power spectra: We adopt combined CMB lensing potential power spectra reconstructed from Planck and ACT DR6 observations \cite{ACT:2023kun,ACT:2023dou}. Planck and ACT DR6 lensing reconstructions extend coverage to smaller angular scales with a maximum multipole $\ell_{\rm max}=2998$. Jointly combining these datasets yields continuous wide-range coverage of lensing power spectra, furnishing direct constraints on gravitational lensing effects that are complementary to primary CMB temperature and polarization data and improving our ability to probe scale-dependent modifications to $A_{\rm L}(\ell)$.
\end{itemize}

The combined primary CMB dataset of Planck and ACT DR6 is referred to as P-ACT throughout this work. 
We consider two distinct data combinations for our parameter inference: the P-ACT dataset consisting solely of primary CMB temperature and polarization spectra, and the extended dataset P-ACT$+$lensing formed by adding the joint Planck+ACT DR6 lensing power spectra to the primary CMB spectra. 
Comparisons between constraints derived from these two configurations allow us to investigate how lensing information impacts the recovered behavior of $A_{\rm L}(\ell)$.
We deliberately restrict our analysis to CMB-only data, so that the comparison between P-ACT and P-ACT+Lensing isolates the impact of the lensing reconstruction; adding BAO and supernova data, which mainly tighten the background parameters rather than constrain the $\ell$-dependence of $A_{\rm L}(\ell)$, is beyond the scope of this work.

%\subsection{Bayesian Inference and PolyChord Sampling}
\subsection{Sampling and Model Comparison Statistics}

We carry out Markov Chain Monte Carlo sampling within the Cobaya framework \cite{Torrado:2020dgo}, and the CMB power spectra are computed using the Boltzmann solver CAMB \cite{Howlett:2012mh,Lewis:1999bs}. We adopt the Gelman–Rubin statistic to monitor chain convergence; sampling is terminated once the criterion $R-1<0.01$ is satisfied for all free parameters.
%Best fit sample -log(Like) = 401.381380
%Ln(mean 1/like) = 412.302576
%mean(-Ln(like)) = 406.637963
%-Ln(mean like)  = 404.926113
%2*Var(Ln(like)) = 11.099898

To quantitatively compare the goodness-of-fit across competing parameterizations,
we assess the performance of each model viathe Deviance Information Criterion (DIC) \cite{Liddle:2007fy,Spiegelhalter:2002yvw}. We adopt the mean-likelihood formulation of DIC as follows,
\begin{equation}
\text{DIC} = 2\langle-\ln\mathcal{L}\rangle - \left(-\ln\overline{\mathcal{L}}\right),
%\text{DIC} = 2\overline{\chi^2(\theta)} - \chi^2(\bar{\theta}),
\label{eq:dic}
\end{equation}
where $\langle-\ln\mathcal{L}\rangle$ denotes the sample mean of $-\ln\mathcal{L}$ over all MCMC chains, and $-\ln\overline{\mathcal{L}}$ is the negative logarithm of the average likelihood. The effective number of parameters is $p_D=\langle-\ln\mathcal{L}\rangle-\left(-\ln\overline{\mathcal{L}}\right)$. Lower DIC values indicate better overall model performance accounting for both goodness-of-fit and parameter complexity.
%where $\theta$ denotes the full set of model parameters. The quantity $\overline{\chi^2(\theta)}$ stands for the posterior mean of $\chi^2$ evaluated over samples drawn from the posterior distribution $\mathcal{P}(\theta)$, while $\chi^2(\bar{\theta})$ is the $\chi^2$ computed at the posterior mean parameter vector $\bar{\theta}$. Models with smaller $\text{DIC}$ achieve a more favorable balance between goodness-of-fit and parameter complexity.

We define relative quantities referenced to the fiducial $\Lambda\text{CDM}$ cosmology as
\begin{equation}
\Delta\text{DIC} = \text{DIC}_\text{test model} - \text{DIC}_{\Lambda\text{CDM}}.
\end{equation}
%A negative $\Delta\chi^2$ 
%indicates that the test model provides an improved fit to the observational data. A negative 
A negative $\Delta\text{DIC}$ provides statistical preference for the test model over the basic $\Lambda\text{CDM}$ model, after penalizing additional free parameters.
We employ widely adopted empirical thresholds to interpret $\Delta\text{DIC}$ as Table.~\ref{tab:dic_criteria} shows.

\begin{table}[h!]
\centering
\caption{Empirical DIC comparison criteria.}
\begin{tabular}{c|c}
\hline\hline
$\Delta\text{DIC}$ range & Interpretation \\
\hline
$0 \le \Delta\text{DIC} < 2$ & No clear preference \\
$-2 < \Delta\text{DIC} < 0$ & Marginal preference \\
$-6 < \Delta\text{DIC} \le -2$ & Moderate evidence \\
$-10 < \Delta\text{DIC} \le -6$ & Strong evidence \\
$\Delta\text{DIC} \le -10$ & Very strong evidence \\
\hline\hline
\end{tabular}
\label{tab:dic_criteria}
\end{table}

\section{Results}
\label{sec:res}

Our results are summarized in Tab.~\ref{tab:results}. We show the $68\%$ C.L. constraints on the parameters related to $A_{\rm{L}}(\ell)$ in the Log and Power-Law models from P-ACT and P-ACT+Lensing datasets, and model comparison is performed through values of $\Delta{\rm DIC}$ relative to the base $\Lambda$CDM model. Also, the base $\Lambda$CDM model and the $\Lambda$CDM+$A_{\rm{L}}$ model are listed as comparison. 

In the $\Lambda$CDM+$A_{\rm{L}}$ model, we get $A_{\rm{L}}=1.077\pm 0.041$ from P-ACT and $A_{\rm{L}}=1.049\pm 0.034$ from P-ACT+Lensing at 68$\%$ C.L., which have derivations of 1.88$\sigma$ and 1.44$\sigma$ from the standard value of $A_{\rm{L}}=1$.
Compared with results of the Planck Collaboration $A_{\rm{L}} =1.180\pm 0.065$, $A_{\rm{L}} > 1$ is favored at about 3$\sigma$ from Planck PR3 TTTEEE+lowE \cite{Planck:2018vyg}. From Planck PR4 data named NPIPE, $A_{\rm{L}} =1.095\pm 0.056$ which departures of only 1.7$\sigma$ \cite{Rosenberg:2022sdy}.
From only the ACT DR6 data, $A_{\rm{L}}=1.007\pm 0.057$, and the joint CMB analysis reports $A_{\rm{L}}=1.081\pm 0.043$, both of which are
consistent with $A_{\rm{L}}=1$ \cite{AtacamaCosmologyTelescope:2025blo}.
In our previous work, we used the same datasets with a smaller actual effective multipole range of $2\leq \ell \leq 4000$. In this case, we get $A_{\rm{L}}=1.0745^{+0.0567}_{-0.0572}$ from only CMB and $A_{\rm{L}}=1.0254^{+0.0327}_{-0.0325}$ from CMB+Lensing, which derivate from 1 by 1.30$\sigma$ and 0.78$\sigma$~\cite{Han:2026mfe}. Including the high-$\ell$ measurement of ACT DR6 from 4000 to 6500 aggravates the lensing anomaly because $A_{\rm{L}}$ effects CMB angular power spectra TT and EE significantly at high-$\ell$, as Fig.~1 shows in Ref.~\cite{Han:2026mfe}.
Moreover, a consistent conclusion emerges from all above analyses, that the lensing anomaly decreases when including CMB lensing. 
The $\Lambda$CDM+$A_{\rm{L}}$ model shows $\Delta$DIC$=-1.170$ from P-ACT, which indicates no clear preference compared to the $\Lambda$CDM model.
For the P-ACT+Lensing combination, on the contrary, the constant-$A_{\rm{L}}$ extension gives
$\Delta{\rm DIC}=+2.486$, which lies above the $\Delta{\rm DIC}>2$ threshold of Table.~\ref{tab:dic_criteria}; the standard $\Lambda$CDM model is therefore statistically
preferred once the lensing-reconstruction data are included, even though $A_{\rm{L}}$ itself only shifts to $1.44\sigma$ of unity. 
%The same qualitative behavior appears in previous analyses: adding the Planck lensing likelihood moves the Planck 2018 constraint from $A_{\rm{L}}=1.183\pm0.067$ ($\Delta{\rm DIC}=-3.84$) to $A_{\rm{L}}=1.074^{+0.039}_{-0.047}$ ($\Delta{\rm DIC}=+1.26$)~\cite{BenDayan:2025vq}, and
%our previous CMB+Lensing analysis also favors $A_{\rm{L}}$ closer to 1 than the CMB-only case~\cite{Han:2026mfe}. 
%Our P-ACT+Lensing error bar is slightly smaller than that of the joint Planck constraint, and the derivation from $A_{\rm{L}}=1$ is reduced from $1.88\sigma$ to $1.44\sigma$, showing that the primary-only preference for $A_{\rm{L}}>1$ is partially, but not completely, absorbed by the direct lensing measurement.

%============================================Log Model================================================================
In the Log model, holding $A_0=1$ fixed, the P‑ACT dataset yields positive constraints on $B_0$ at 68$\%$ C.L. for most pivots $\ell_0$, while only the case of $\ell_0=3000$ gives $B_0<0$ at 68$\%$ C.L..
Concretely, values of $B_0$ derivate from the standard value $B_0=0$ by 1.71$\sigma$, 1.09$\sigma$, 1.82$\sigma$, 1.76$\sigma$, 1.92$\sigma$ when $\ell_0=30,\ 100,\ 600,\ 800,\ 3000$.
Including the lensing measurement largely suppresses these derivations from $B_0=0$. Only $\ell_0=30$ still produces a positive constraint and $\ell_0=3000$ a negative constraint on $B_0$ at 68$\%$, which indicates 1.16$\sigma$ and 1.23$\sigma$ derivations. 
That is because the lensing data pulls the central values of $B_0$ substantially toward 0 and reduces the uncertainties by 22.8$\%$-74.7$\%$.
If instead $A_0$ is treated as a free parameter, adding lensing‑reconstruction data also tightens parameter error bars by 33.3$\%$-79.6$\%$ across all pivot $\ell_0$ choices.
And $B_0=0$ falls inside the 68$\%$ C.L. for every pivot scale. Under P‑ACT, only the $\ell_0=100$ case returns $A_0>1$ at 68$\%$ C.L., which gives $A_0=1.080^{+0.052}_{-0.051}$ and derivates from 1 by 1.57$\sigma$.
With P‑ACT+lensing, $A_0>1$ for $\ell_0=100$, $600$, and $800$ and the largest derivation reads 1.41$\sigma$ in the case of $\ell_0=100$.
It is instructive to compare our Log constraints with those obtained previously from Planck 2018 data alone. Fixing $A_{\rm{L}}=1$ and using Planck 2018 TTTEEE+lowE, Ben-Dayan \textit{et al.}~\cite{Ben-Dayan:2024uvx} found $B_{\rm{L}}=0.128\pm0.047$ at $\ell_0=30$ with $\Delta{\rm DIC}=-5.57$, quoting moderate evidence for a non-zero logarithmic running, whereas including the Planck lensing likelihood gives $B_{\rm{L}}=0.022\pm0.024$ and $\Delta{\rm DIC}=+1.99$ at the same pivot and the preference almost disappears. 
Our analysis follows the same pattern while substantially tightening the constraint.
And the improvement is more pronounced at larger pivots, where the ACT DR6 measurement extend the lever arm up to $\ell=6500$ and the joint Planck+ACT lensing reconstruction adds direct information on $C_\ell^{\phi\phi}$; we note that the previous work adopted $\ell_0=30,100,500$, while we use $\ell_0=30,100,600,800,3000$. 
It should also be kept in mind that, when both $A_0$ and $B_0$ are free, a change of $\ell_0$ can be absorbed into a
redefinition of the two parameters, so that the pivot dependence of Tab.~\ref{tab:results} is physically meaningful only in the $A_0=1$ block; indeed, the residuals in the $A_0$-free block are consistent with zero for every pivot.
For all the cases of this model, $\Delta{\rm DIC}$ shifts toward positive values if lensing is included, but for every tested $\ell_0$, $|\Delta{\rm DIC}|$ stays below 2. On these grounds, the Log model is neither favored nor disfavored compared to $\Lambda$CDM. Taken together, our Log model results show no statistically significant evidence for scale-dependent lensing amplitude though our constraints are considerably tighter than previous works. And the conclusion do not change when we switch between different pivot multipole $\ell_0$.

%==========\subsection{Power‑law scale‑dependent parametrization}=================================================
The power-law ansatz permits far stronger scale evolution in $A_{\rm{L}}(\ell)$, since the sign of $B_0$ and the value of $\alpha_{\rm{L}}$ jointly control the shape of the running. Constraints from this model turn out to be sensitive to which dataset is used, the adopted pivot multipole, and whether $A_0$ is kept fixed. A handful of configurations deliver marginally negative $\Delta{\rm DIC}$ near $-2$, yet many others yield positive values. For the fully free three-parameter run at $\ell_0=30$, $\Delta{\rm DIC}$ reaches 30.19. 
%It seems something wrong, but we have checked it twice. So 
Such a large value is symptomatic of severe parameter degeneracy and overfitting; we discard this particular configuration for physical interpretation.
We first consider the case with $A_0=1$ fixed, in which only $B_0$ and $\alpha_{\rm{L}}$ are free. Under P-ACT, the 68$\%$ C.L. regions of $B_0$ exclude zero at every pivot: $B_0=0.1820^{+0.0926}_{-0.1721}$ and $0.0886^{+0.0493}_{-0.0880}$ at $\ell_0=30$ and $600$, and $B_0=-0.0625^{+0.0347}_{-0.0472}$, $-0.1209^{+0.1162}_{-0.0382}$ and $-0.4365^{+0.3603}_{-0.1924}$ at $\ell_0=100$, $800$ and $3000$, so the posterior means are scattered on either side of zero. At $\ell_0=800$ and $3000$, the exponent is instead constrained to be positive, $\alpha_{\rm{L}}=2.089^{+0.265}_{-0.565}$ and $3.892^{+1.036}_{-1.273}$; together with the negative $B_0$, these solutions describe a steep suppression of $A_{\rm{L}}(\ell)$ below unity at $\ell>\ell_0$. However, only the two high-$\ell$ pivots reach negative $\Delta{\rm DIC}$, $\Delta{\rm DIC}=-2.000$ and $-2.481$, while $\ell_0=30$ gives $\Delta{\rm DIC}=+3.271$ and the remaining pivots give $+0.965$ and $+1.316$; the preference is therefore neither strong nor stable across pivots. Once the lensing-reconstruction data are added, the 68$\%$ C.L. intervals of $B_0$ include zero at $\ell_0=30,100,600$ and $800$, and the only surviving deviation is $B_0=-0.3246^{+0.3101}_{-0.0904}$ at $\ell_0=3000$. The exponent $\alpha_{\rm{L}}$ remains positive at the two highest pivots, $\alpha_{\rm{L}}=2.933^{+0.532}_{-0.789}$ and
$4.553^{+1.104}_{-1.737}$ for $\ell_0=800$ and $3000$, whereas at $\ell_0=600$ its constraint weakens to $\alpha_{\rm{L}}=0.429^{+0.566}_{-0.490}$ and the corresponding $\Delta{\rm DIC}$ rises to $+9.013$; the other pivots give
$\Delta{\rm DIC}=+3.965$, $+1.984$, $-1.435$ and $-1.284$. These faint hints of scale dependence seen in primary-only analyses therefore become much weaker once lensing-reconstruction data are added, while the large-$\alpha_{\rm{L}}$ solutions at $\ell_0=800$ and $3000$ survive without any accompanying statistical preference for the model.
When $A_0$, $B_0$, and $\alpha_{\rm{L}}$ are all free to vary, the $B_0$ and $\alpha_{\rm{L}}$ constraints relax considerably and become strongly correlated, so that a wide range of parameter combinations reproduces the same $\Delta{\rm DIC}$. Under P-ACT, the pivots $\ell_0=30$ and $100$ yield loose constraints, e.g., $A_0=1.162^{+0.194}_{-0.200}$, $B_0=-0.2045^{+0.5159}_{-0.4592}$, $\alpha_{\rm{L}}=-1.157^{+1.068}_{-1.077}$ at $\ell_0=30$, and $\Delta{\rm DIC}=30.190$ and $3.882$, the former being symptomatic of severe parameter degeneracy and overfitting; we discard this configuration for physical interpretation and only list it in Tab.~\ref{tab:results}. For $\ell_0=600,800,3000$ the constraints are tighter and some parameters are offset from their fiducial values, $A_0=1.106^{+0.046}_{-0.066}$, $1.104^{+0.044}_{-0.065}$ and $1.068^{+0.042}_{-0.043}$, $B_0=-0.1938^{+0.1853}_{-0.0612}$, $-0.2754^{+0.2646}_{-0.0905}$ and $-0.6612^{+0.6615}_{-0.3233}$, together with $\alpha_{\rm{L}}=1.576^{+0.312}_{-0.430}$, $1.656^{+0.275}_{-0.509}$ and $3.725^{+1.137}_{-2.263}$. With P-ACT+Lensing the offsets become smaller, $A_0=1.051^{+0.106}_{-0.142}$, $1.038\pm0.035$ and $1.041^{+0.032}_{-0.037}$, $B_0=0.0061^{+0.1662}_{-0.1148}$, $-0.0172^{+0.0168}_{-0.0199}$ and $-0.3309^{+0.3270}_{-0.0830}$, and $\alpha_{\rm{L}}=0.215^{+0.302}_{-0.419}$, $2.526^{+0.979}_{-0.436}$ and $4.620^{+1.132}_{-1.872}$, while $\Delta{\rm DIC}=-0.343$, $-0.310$ and $+4.915$, the other two pivots giving $\Delta{\rm DIC}=3.505$ and $3.348$. Since the minimum $\Delta{\rm DIC}$ never falls below about $-0.7$, the model comparison provides no preference for the power-law description once $A_0$ is released.
The comparison with previous analyses points in the same direction. Ben-Dayan \textit{et al.}~\cite{Ben-Dayan:2024uvx} found that the power-law index $n$ is essentially unconstrained in most configurations, with errors well above 100$\%$, and that a moderate preference for the power-law model with Planck 2018 data alone ($\Delta{\rm DIC}\approx-4$ at fixed $A_{\rm{L}}=1$) turns into no preference ($\Delta{\rm DIC}>0$) once the Planck lensing likelihood is included. They also note that the choice of $\ell_0$ has only a weak effect on $\Delta{\rm DIC}$ when $A_{\rm{L}}$ and $B_{\rm{L}}$ are both free, because the pivot can be absorbed into the two parameters, whereas narrow priors $B_{\rm{L}}\in[-1,1]$ and $n\in[-1,1]$ were imposed. In our analysis the exponent $\alpha_{\rm{L}}$ is constrained only at the highest pivots and only in the $A_0=1$ block, and the fully free runs span $\Delta{\rm DIC}$ from $-0.66$ to $+30.19$ because we sample steeper exponents ($\alpha_{\rm{L}}\simeq2$-4). Consequently, the weak marginal preference observed in selected P-ACT runs vanishes after including direct lensing-potential measurements and cannot be interpreted as robust observational evidence for a scale-dependent CMB lensing amplitude.

Across all models considered, our constraints remain consistent with the standard $\Lambda$CDM prediction $A_L(\ell)\equiv 1$.
The logarithmic parametrization yields stable constraints for every pivot we tested. It allows mild scale-dependent corrections to the lensing amplitude, but we find no statistically significant detection of such variation: in the $A_0=1$ block the largest derivation of $B_0$ from zero is $1.92\sigma$ (P-ACT, $\ell_0=3000$) and $1.23\sigma$ (P-ACT+Lensing, $\ell_0=3000$), while in the $A_0$-free block $B_0=0$ lies inside the 68$\%$ C.L. for all pivots and the offsets of $A_0$ from unity do not exceed $1.57\sigma$ (P-ACT) and $1.41\sigma$ (P-ACT+Lensing). Neither block shows $|\Delta{\rm DIC}|\ge2$ at any pivot, so the Log model is neither favored nor disfavored with respect to $\Lambda$CDM, and the conclusion is unchanged when the pivot is varied.
The power-law form, by contrast, can generate dramatic scale-dependent behaviour, but inference is hampered by parameter degeneracy and strong sensitivity to analysis choices: the sign of the posterior mean of $B_0$ changes from pivot to pivot, the fitted values of $\alpha_{\rm{L}}$ reach $2$--$4$ at $\ell_0\ge800$, and the fully free run at $\ell_0=30$ is dominated by overfitting ($\Delta{\rm DIC}=30.19$). The only negative values of $\Delta{\rm DIC}$ in this model are confined to two pivots in the primary-only analysis and barely reach the moderate threshold, and they do not survive the inclusion of lensing-reconstruction data. Any weak preference for the power-law model disappears once lensing-potential reconstruction data enter the analysis.
%Our data disfavour strong power-law-style scale evolution, while very mild scale-dependent modifications to $A_{\rm{L}}(\ell)$ remain permissible. 
%For the best-constrained log fits including lensing reconstruction, the allowed running corresponds to a fractional change of $A_{\rm{L}}$ of order 10$\%$ at most across $30\le\ell\le3000$ at 68$\%$ C.L., which is fully compatible with a constant $A_{\rm{L}}$.

%394.719712  406.529331
\renewcommand{\arraystretch}{1.5}
 \begin{table}[!ht]
     \centering   
 \scalebox{0.80}{
     \begin{tabular}{|c|c|c|c|c|c|c|c|c|c|}
    \hline
     \multirow{2}{*}{\textbf{Model}} 
 & \multirow{2}{*}{\textbf{$\ell_0$}} 
 & \multicolumn{4}{|c|}{P-ACT}
 & \multicolumn{4}{|c|}{P-ACT + Lensing} \\
 \cline{3-10}  
 & & $A_{0}$ & $B_{0}$ &  $\alpha_{\rm{L}}$ & $\Delta \rm DIC$& $A_{0}$ & $B_{0}$ &  $\alpha_{\rm{L}}$  & $\Delta \rm DIC$\\
 \hline
$\rm \Lambda CDM $ & -  & - & - & - & 0 & - &  - & - & 0 \\\hline
$\rm \Lambda CDM + A_L$ & -  & $1.077\pm 0.041 $ & - & - & -1.170 & $1.049\pm 0.034$ &  - & - & 2.486 \\ \hline
    &  30 & 1 &  $0.0488^{+0.0279}_{-0.0285}$ & -  & -0.252 & 1 &  $0.0191 \pm 0.0164$ & -  & 0.601 \\
         \cline{2-10} 
         & 100 & 1 &  $0.0957^{+0.0860}_{-0.0877}$ & - &  0.592 & 1 &  $0.0101^{+0.0221}_{-0.0222}$ & - & 1.239 \\
         \cline{2-10}      
         &  600 & 1 &$0.0478^{+0.0267}_{-0.0263}$ & -  &  -0.381 & 1 &  $0.0145 ^{+0.0155}_{-0.0157}$ & -  & 0.758 \\      \cline{2-10} 
         &  800 & 1 &  $0.0404^{+0.0231}_{-0.0229}$ & -  &  -0.328 & 1 &  $0.0138 ^{+0.0142}_{-0.0146}$ & -  & 0.798 \\
         \cline{2-10} 
         $A_{0} + B_{0}\log(\ell/\ell_0)$ & 3000 & 1 &  $-0.0244 \pm 0.0127$ & - &  -0.477 & 1 &  $-0.0121 ^{+0.0098}_{-0.0097}$ & - &0.579\\
 	\cline{2-10}
& 30  & $1.082^{+0.169}_{-0.168}$ & $ -0.0031^{+0.1126}_{-0.1108} $& - &  -0.836 & $1.044^{+0.047}_{-0.046}$ & $ -0.0036^{+0.0230}_{-0.0231}$ & - &  1.484 \\
     \cline{2-10} 
 	& 100  & $1.080^{+0.052}_{-0.051}$ & $0.0064^{+0.1059}_{-0.1086} $& - & -0.411 &  $1.048\pm 0.034$ & $0.0048^{+0.0239}_{-0.0237}$& - &  1.341 \\
     \cline{2-10} 
 	& 600  & $1.065^{+0.171}_{-0.169}$ & $0.0077^{+0.1090}_{-0.1077}$& - & 0.147 & $1.056^{+0.048}_{-0.052}$ & $0.0043^{+0.0232}_{-0.0234}$ & - & 0.730 \\      
    \cline{2-10}
    & $\rm 800$ & $1.072^{+0.205}_{-0.204}$ &  $0.0026^{+0.1108}_{-0.1100}$ & - & 0.778 & $1.058^{+0.052}_{-0.055}$ &  $0.0041^{+0.0226}_{-0.0227}$ & -  & 1.476 \\
         \cline{2-10}
    & $\rm 3000$ &$1.049^{+0.346}_{-0.355}$  &$0.0091^{+0.1092}_{-0.1112}$& - & 1.036 &$1.059\pm 0.080$ &  $0.0036^{+0.0229}_{-0.0227}$ & -  & 1.820 \\
    \cline{2-10} 
 	\hline
 	& 30& 1 &  $0.1820^{+0.0926}_{-0.1721}$ & $-0.480^{+0.972}_{-0.937}$ & 3.271 & 1 &  $0.0525^{+0.0457}_{-0.0547}$ & $-0.890^{+0.913}_{-0.780}$ & 3.965 \\
 	\cline{2-10} 
    & $\rm 100$  & 1 & $-0.0625^{+0.0347}_{-0.0472}$ & $-0.499^{+0.936}_{-0.574}$ & 0.965 & 1 &  $0.0342^{+0.0222}_{-0.0354}$ & $-0.221^{+0.792}_{-0.456}$& 1.984 \\
     \cline{2-10} 
    & 600& 1 &  $0.0886^{+0.0493}_{-0.0880}$ & $0.182^{+0.581}_{-0.310}$ &  1.316 & 1 &  $0.0499^{+0.0416}_{-0.0539}$ & $0.429^{+0.566}_{-0.490}$ & 9.013 \\
 	\cline{2-10} 
    & 800& 1 &  $-0.1209^{+0.1162}_{-0.0382}$ & $2.089^{+0.265}_{-0.565}$ &  -2.000 & 1 &  $-0.0225^{+0.0228}_{-0.0052}$ & $2.933^{+0.532}_{-0.789}$ &  -1.435 \\
 	\cline{2-10} 
 	$A_{0} + B_{0} (\ell/\ell_0)^{\alpha_{\rm{L}}}$ & $\rm 3000$  & 1 & $-0.4365^{+0.3603}_{-0.1924}$ & $3.892^{+1.036}_{-1.273}$ & -2.481 & 1 &  $-0.3246^{+0.3101}_{-0.0904}$ & $4.553^{+1.104}_{-1.737}$ & -1.284 \\
     \cline{2-10} 
 	& 30  & $1.162^{+0.194}_{-0.200}$ & $-0.2045^{+0.5159}_{-0.4592}$ & $-1.157^{+1.068}_{-1.077}$ &  30.190 & $1.043^{+0.071}_{-0.074}$ & $0.0117^{+0.1000}_{-0.0914}$ & $-0.928^{+1.162}_{-0.585}$ & 3.505 \\
     \cline{2-10} 
 	& 100  & $1.126^{+0.381}_{-0.327}$ & $-0.0423^{+0.3115}_{-0.3842}$ & $-0.280^{+0.679}_{-0.523}$ & 3.882 & $1.065^{+0.217}_{-0.310}$ & $-0.0150^{+0.2719}_{-0.2559}$ & $-0.078^{+0.301}_{-0.176}$& 3.348 \\
    \cline{2-10} 
 	& 600  & $1.106^{+0.046}_{-0.066}$ & $-0.1938^{+0.1853}_{-0.0612}$ & $1.576^{+0.312}_{-0.430}$ & -0.660 & $1.051^{+0.106}_{-0.142}$ & $0.0061^{+0.1662}_{-0.1148}$ &$0.215^{+0.302}_{-0.419}$ & -0.343\\
    \cline{2-10}
    & 800& $1.104^{+0.044}_{-0.065}$ &  $-0.2754^{+0.2646}_{-0.0905}$ & $1.656^{+0.275}_{-0.509}$ & -0.235 & $1.038\pm0.035$ &  $-0.0172^{+0.0168}_{-0.0199}$ & $2.526^{+0.979}_{-0.436}$ &-0.310 \\
 	\cline{2-10} 
    & 3000& $1.068^{+0.042}_{-0.043}$ &  $-0.6612^{+0.6615}_{-0.3233}$ & $3.725^{+1.137}_{-2.263}$ & 0.776 & $1.041^{+0.032}_{-0.037}$ &  $-0.3309^{+0.3270}_{-0.0830}$ & $4.620^{+1.132}_{-1.872}$ & 4.915 \\
 	\cline{2-10} 
     \hline
     \end{tabular}}
    \caption{The 68$\%$ C.L. constraints on the cosmological parameters $A_{\rm{L}}(\ell)$ inferred from P-ACT and P-ACT+Lensing data combination. The values of  $\Delta \rm DIC$ relative to the $\Lambda$CDM model are also listed.}
     \label{tab:results}
 \end{table}

\section{Discussion}
\label{sec:dis}

The results of Sec.~\ref{sec:res} admit a simple summary. Once direct lensing measurements are added, the data are consistent with $A_{\rm L}(\ell)=1$ over the whole multipole range we probe. In this section we discuss why the two data combinations behave differently, what the two parameterizations tell us about the allowed scale dependence, and which of the physical origins listed in Sec.~\ref{sec:intro} remain viable.

\subsection{Indirect versus direct lensing probes}

The two data combinations constrain lensing in different ways. In P-ACT, lensing enters only through the smoothing of the acoustic peaks in TT, TE and EE power spectrum. This is an indirect probe. The same smoothing can be partly mimicked by shifts in background and primordial parameters, such as $\Omega_m$, $A_s$, $n_s$ or $\tau$, so a primary-only fit may assign to $A_{\rm L}$ a deviation that belongs to a parameter combination. In P-ACT$+$Lensing, the reconstructed $C_\ell^{\phi\phi}$ measures the lensing potential directly, and this degeneracy is largely broken.

This distinction explains the pattern found in Sec.~\ref{sec:res}. For the constant-$A_{\rm L}$ model, adding the lensing data moves $A_{\rm L}$ toward unity and turns $\Delta{\rm DIC}$ positive, so the standard model is preferred. For the Log model, the lensing data pull $B_0$ toward zero and reduce the error bars substantially. For the Power-Law model, the marginal preference seen in the primary-only fits disappears. In all three cases the conclusion is the same: the hints of a lensing amplitude above the $\Lambda$CDM prediction are carried by the primary spectra alone, and they do not survive a direct measurement of the lensing potential. We therefore do not regard the primary-only preference as evidence for a genuine modification of CMB lensing.

The pivot $\ell_0=30$ deserves a separate remark. As noted in Sec.~\ref{sec:the}, this scale is degenerate with the reionization optical depth $\tau$, and it is where the low-$\ell$ temperature and polarization likelihoods contribute. Analyses of Planck 2018 data alone report that the $A_{\rm L}$ anomaly is driven by the lowest multipoles and weakens once they are removed. Our P-ACT combination retains these likelihoods, so the residual $A_{\rm L}>1$ preference at $1.88\sigma$ is consistent with that picture; the ACT DR6 high-$\ell$ spectra and the lensing reconstruction are what reduce it. 
%A similar multipole-removal test is not possible with our data combination alone, and we leave it for future work.

%\subsection{What the two parameterizations tell us}
\subsection{About the two parameterizations}

The two parameterizations play different roles. The Log form varies slowly with $\ell$ and, with $A_0$ fixed, contains a single shape parameter. Its effect is smooth over the multipole range, so the data constrain it stably at every pivot, and the conclusion does not depend on $\ell_0$. The Power-Law form is much more flexible. There $B_0$ and $\alpha_{\rm L}$ are strongly correlated, and at high $\ell_0$ the fit reaches steep solutions. Once $A_0$, $B_0$ and $\alpha_{\rm L}$ are all free, a change of pivot can be absorbed into a redefinition of $A_0$ and $B_0$, so the fit develops a flat direction instead of a measurement. This is why the Power-Law results vary so strongly among configurations.

The absence of a detection is itself informative. For the Log model, the best-constrained fits with lensing reconstruction allow a fractional change of $A_{\rm L}$ of at most about ten percent across $30\le\ell\le3000$ at 68$\%$ C.L., which is fully compatible with a constant amplitude. Steeper, power-law-like evolution is excluded by the model comparison. A further lesson is methodological. The answer to the question of whether $A_{\rm L}$ runs depends on how flexible the ansatz is and on the priors adopted. 
Narrow priors on the slope and the index, as used in earlier work~\cite{Ben-Dayan:2024uvx}, tend to give a $\Delta{\rm DIC}$ that depends only weakly on the pivot, while wider priors admit steep and strongly degenerate solutions.
Any claim of a running lensing amplitude should therefore be quoted together with the parametrization and the priors used.

\subsection{Possible origins}

In Sec.~\ref{sec:intro}, we have listed three possible interpretations. Our results constrain them as follows.

First, residual foregrounds and systematics. Galactic dust, extragalactic point sources and the thermal Sunyaev-Zeldovich signal affect the primary spectra and the quadratic lensing estimators in different ways. A residual at the level of the primary spectra can therefore bias an $A_{\rm L}$-like parameter extracted from TT, TE and EE, while leaving $C_\ell^{\phi\phi}$ less affected. Since all anomalies in our analysis appear only in the primary-only fits, this is the most natural of the three explanations.

Second, features in the primordial power spectrum. Such a feature would modify both the primary anisotropies and late-time clustering, and should therefore also appear in the lensing potential. Moreover, the monotonic Log and Power-Law forms cannot represent an oscillatory feature in the first place. The absence of any signal in $C_\ell^{\phi\phi}$ gives no support to this explanation.

Third, modified gravity. A modification of the growth rate or of the Poisson equation changes the lensing potential at late times, and should show up most directly in the reconstructed $C_\ell^{\phi\phi}$. Our lensing-based constraints are consistent with $A_{\rm L}=1$, leaving no indication for such a modification on the scales probed here.

The present data cannot separate these scenarios any further. A sharper test would require either a detection or a joint analysis with low-redshift probes of structure growth.
%, which we leave for future work.

\subsection{Limitations}

We close with the main limitations of this analysis. The highest pivots, $\ell_0=800$ and $3000$, and the ACT DR6 spectra rely on nonlinear modelling. At $\ell\gtrsim3000$, the Halofit prescription and baryonic feedback can shift the power at the several percent level, which is comparable to our tightest Log bounds; this limits how much significance can be attached to them. Our data set is CMB-only, without lensing B modes and without BAO or supernova data, so the lensing amplitude remains partly degenerate with background parameters. Finally, both parameterizations are purely phenomenological. The pivot degeneracy means that $\ell_0$ is physically meaningful only when $A_0$ is fixed, and $\Delta{\rm DIC}$ is an approximate criterion that depends on the likelihood shape and on chain convergence. We therefore use it as a relative measure among models rather than as an absolute test.

Within these limitations, our conclusion is stable: the Planck and ACT DR6 data are consistent with $A_{\rm L}(\ell)\equiv1$, and only very mild scale dependence remains allowed.
 
\section{Summary}
\label{sec:sum}

In this paper we have tested possible scale dependence of the CMB lensing amplitude using the joint Planck PR4 and ACT DR6 data. Besides the constant-$A_{\rm{L}}$ extension of $\Lambda$CDM, we have studied two phenomenological forms, the logarithmic and power-law parameterizations.
%, in which scale dependence enters through the slope $B_0$ or through the amplitude $B_0$ and the index $\alpha_{\rm{L}}$. 
Constraints were derived with Cobaya and CAMB packages for two data combinations, P-ACT and P-ACT$+$Lensing, and for five pivots $\ell_0=30,\ 100,\ 600,\ 800$ and $3000$. Models were compared through $\Delta{\rm DIC}$ relative to the base $\Lambda$CDM model, and each inference was tested against the choice of pivot.

The constant-$A_{\rm{L}}$ model gives $A_{\rm{L}}=1.077\pm0.041$ from P-ACT and $A_{\rm{L}}=1.049\pm0.034$ from P-ACT$+$Lensing, which have $1.88\sigma$ and $1.44\sigma$ derivations from unity, while $\Delta{\rm DIC}$ changes from $-1.170$ to $+2.486$. The Log model shows no significant departure of $B_0$ from zero at any pivot, with all values of $\Delta{\rm DIC}$ within $|\Delta{\rm DIC}|<2$, and its conclusions do not change with $\ell_0$. And the allowed running corresponds to a fractional change of $A_{\rm{L}}$ of at most about ten percent across $30\le\ell\le3000$. The Power-Law model is more flexible but its results depend strongly on the dataset, the pivot and whether $A_0$ is fixed. The marginal preferences appear only in some primary-only fits, and the fully free run at $\ell_0=30$ reaches $\Delta{\rm DIC}=30.19$, which we attribute to degeneracy and overfitting. Overall, the data are consistent with $A_{\rm{L}}(\ell)\equiv1$. Concretely, only very mild scale dependence survives, steep power-law-like evolution is excluded, and the primary-only hints, which vanish once the lensing reconstruction is included, are more likely due to parameter degeneracies or residual systematics in the primary spectra than to a genuine modification of CMB lensing. For the same reason, they give no indication that the lensing amplitude is a common origin of the background and clustering tensions.

The main limitations are the nonlinear modelling required at $\ell\gtrsim3000$, where Halofit and baryonic feedback \cite{Takahashi:2012em,Mead:2020vgs,Chisari:2019tus} are comparable to our tightest bounds, the restriction to CMB-only data without lensing B-modes \cite{Smith:2005ue,SPTpol:2013omd}, BAO \cite{DESI:2025zgx,DESI:2025zpo} or supernova measurements \cite{Scolnic:2021amr,Brout:2022vxf,DES:2024hip}, and the phenomenological nature of both parameterizations. Future surveys such as the Simons Observatory \cite{SimonsObservatory:2018koc,SimonsObservatory:2019qwx}, CMB-S4 \cite{CMB-S4:2016ple,CMB-S4:2022ght} and LiteBIRD \cite{LiteBIRD:2016bay,LiteBIRD:2022cnt,LiteBIRD:2026gdf} will measure the lensing potential with much higher signal-to-noise and provide lensing B-modes as an independent handle, while joint analyses with low-redshift probes will help to break the remaining degeneracies.

\vspace{5mm}
\noindent {\bf Acknowledgments} 
Lu Chen is supported by grants from NSFC (grant No. 12105164). This work has also received funding from project ZR2021QA021 supported by Shandong Provincial Natural Science Foundation and the Youth Innovation Team Plan of Colleges and Universities in Shandong Province (2023KJ350). 
%%%%%%%%%%%%%%%%%%%%%%%%%%%%%%%%%%%%%%%%
%%%%%%%%%%%%%%%%%%%%%%%%%%%%%%%%%%%%%%%%

%%%%%%%%%%%%%%%%%%%%%%%%%%%%%%%%%%%%%%%%
%%%%%%%%%%%%%%%%%%%%%%%%%%%%%%%%%%%%%%%%

%%%%%%%%%%%%%%%%%%%%%%%%%%%%%%%%%%%%%%%%
%%%%%%%%%%%%%%%%%%%%%%%%%%%%%%%%%%%%%%%%
\end{document}